\documentclass{article}
\usepackage{spconf,amsmath,amssymb,graphicx,booktabs,multirow,url,balance}
\usepackage[table]{xcolor}
\usepackage[hidelinks]{hyperref}

\title{When the Output Goes Silent: Diagnosing Temporal Readout Mismatch in Streaming Sortformer}
\name{Wenxuan He$^{1}$ \quad Zewei Li$^{1}$ \quad Yongke Yang$^{1}$ \quad Yunpeng Li$^{1}$ \quad Yuze Li$^{1}$ \quad Yin Cao$^{2}$ \quad Shan Liang$^{1,*}$}
\address{{\normalsize $^{1}$ Academy of Artificial Intelligence and Advanced Technology, Xi'an Jiaotong-Liverpool University, Suzhou, China}\\[-2pt]
{\normalsize $^{2}$ Institute of Acoustics, Chinese Academy of Sciences, Beijing, China; $^{*}$ Corresponding author}}

\newcommand{\bone}{\mathbf{1}}

\definecolor{gain}{RGB}{232,244,236}
\definecolor{loss}{RGB}{250,235,232}
\begin{document}
\ninept
\maketitle

\begin{abstract}
In streaming end-to-end neural diarization, a missed-speech output alone does not reveal whether speech evidence was lost in the representation or retained but not read out. We study this ambiguity in Streaming Sortformer, a representative recent architecture that can exhibit all-slot suppression, where all speaker slots become inactive during single-speaker speech. This failure accounts for 48.2\% of miss time in our analysis. The two cases require different improvement strategies. Tracing the failure inward, we find that the correct speaker often remains top-ranked and suppressed speech remains separable from silence before the speaker head. Access to preceding hidden states improves this separation, and preserving their order adds another gain. We call this temporal readout mismatch, where speech evidence is distributed across hidden states but not fully exploited by the framewise speaker head. This diagnosis motivates Hidden-Evidence Top-Slot Recovery (HTR), which detects missed speech with a lightweight causal reader receiving the pre-head state sequence and assigns speaker identity using the original ranking, without retraining Sortformer. HTR reduces baseline pooled DER by 4.08--4.64 points and outperforms global threshold retuning across three analysis corpora. These results indicate that similar failures should be addressed first at the readout interface rather than through representation retraining.
\end{abstract}


\section{Introduction}
\label{sec:intro}

Streaming end-to-end neural diarization (EEND) predicts who speaks when as audio arrives, including overlapping speech~\cite{park2022review,fujita2019eend,fujita2019selfattention,horiguchi2020eda}. It must preserve speaker identity across chunks under limited latency~\cite{xue2021stb,xue2021flex}. Progress is largely assessed through diarization error rate (DER), latency, and speaker tracking~\cite{coria2021overlap,liang2024framewise}. Final system performance alone is insufficient for diagnostic purposes~\cite{bredin17_interspeech}, and output errors reveal missed speech but leave its internal cause unresolved. A missed segment may reflect a representation that no longer distinguishes speech from silence or a readout that fails to use information still present in the representation. The miss alone does not distinguish between these explanations. Because the two explanations call for different improvement strategies, identifying the source of the failure is essential.

Streaming Sortformer provides a clear case for investigating this distinction. This recent streaming EEND architecture combines arrival-time speaker ordering with a speaker cache~\cite{park2025sortformer,medennikov2025streaming}. Its encoder produces hidden states containing temporal context, and its speaker head maps each state independently to activity scores for four speaker slots. During some single-speaker regions, all four slots become inactive, a failure we call all-slot suppression. The system reports silence despite ongoing speech. This failure accounts for nearly half of baseline missed-speech time in our analysis. Examining the hidden states alongside these outputs lets us locate the failure between temporal encoding and activity readout.

\begin{figure*}[t]
\centering
\includegraphics[width=\textwidth]{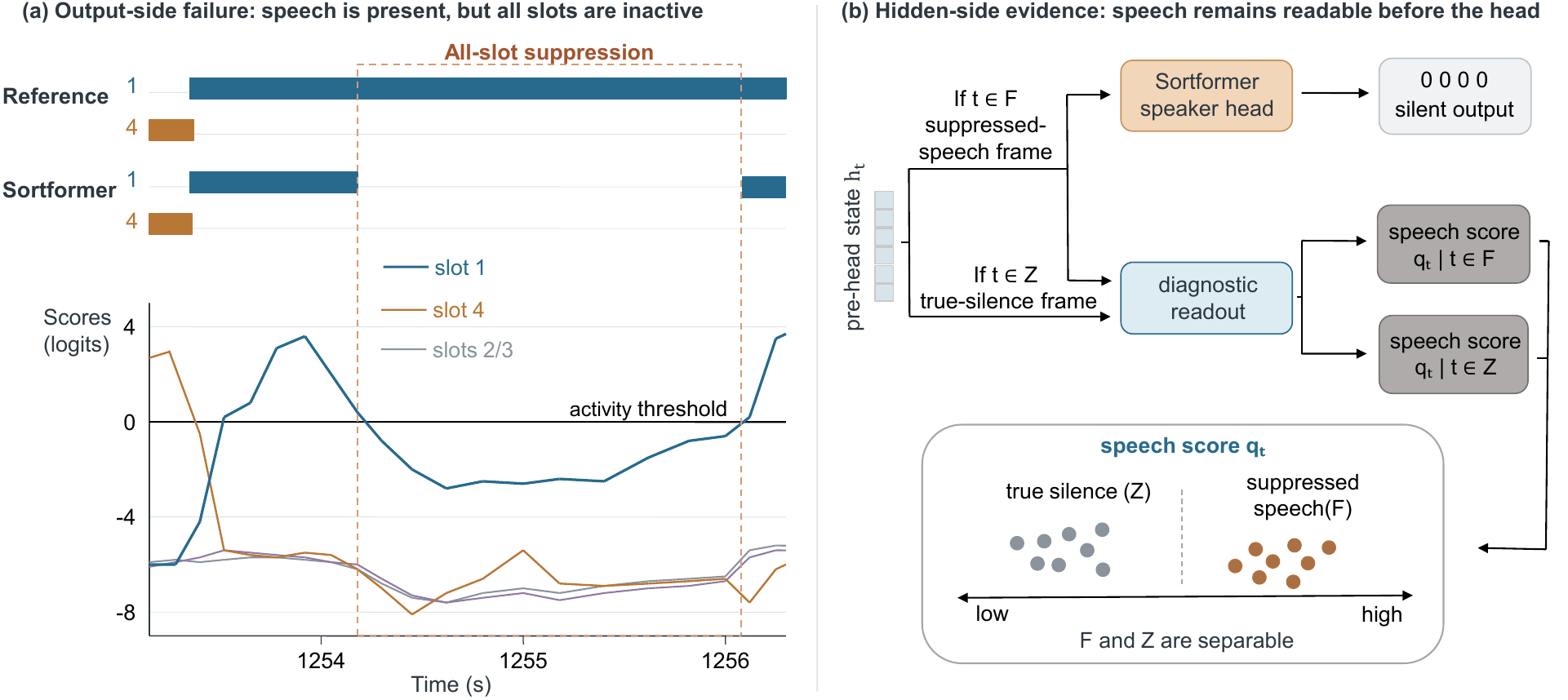}
\caption{Information retained during all-slot suppression. (a) An AISHELL-4 development segment at the 1.04-s operating point. Reference speech continues through the shaded interval, and the correct slot remains highest-scoring despite all four activities being zero. (b) Diagnostic readout of the frozen pre-head representation, trained on $S/Z$ and evaluated on $F/Z$. S denotes correctly detected single-speaker speech, F suppressed speech, and Z true silence. The score separation is schematic. Sec.~2.2 reports the measured AUROC.}
\label{fig:retained_information}
\end{figure*}

We approach this question through representation analysis, using controlled readers to examine retained information~\cite{alain2016probes,belinkov2017analyzing,belinkov2019analysis,pasad2021layerwise,pasad2023layerwise}. We first inspect the output scores to assess how much speaker information remains available during suppression, then test the pre-head representation for evidence of speech presence. We find that the correct speaker often retains the highest score, and a diagnostic reader still distinguishes suppressed speech from silence, as illustrated in Fig.~\ref{fig:retained_information}. The presence of this information directs the analysis toward the readout. A causal reader distinguishes suppressed speech from silence more reliably than a matched reader restricted to the current hidden state, as shown in Fig.~\ref{fig:mechanism_readout}. Shuffling the preceding hidden states reduces this advantage, revealing a further contribution from their temporal order. These findings identify a temporal readout mismatch. Speech evidence remains available across neighboring hidden states, but the framewise speaker head does not fully use it.

This diagnosis motivates a recovery mechanism that avoids the cost of retraining the full streaming EEND model. The hidden sequence retains speech evidence, and the output ranking often preserves speaker identity. Hidden-Evidence Top-Slot Recovery (HTR) applies a causal reader to the pre-head sequence to detect speech in suppressed frames, then uses the original ranking to select the speaker, without retraining Sortformer. This directly targets the temporal readout mismatch. If suppression simply reflected a conservative activity threshold, global threshold retuning should suffice. If final speaker logits carried enough temporal information, a causal reader of those logits should match HTR. HTR outperforms both controls and reduces pooled DER by 4.08--4.64 points on the three analysis corpora. Without corpus-specific retuning, it also reduces DER on three additional corpora, including two outside Sortformer's training domain.

Our main contribution is to show how missed speech can arise when a framewise speaker head fails to use temporal evidence retained by its encoder. HTR demonstrates that reading this evidence over time can restore speech activity without relearning the representation or speaker identity. For similar streaming architectures, when the encoder retains the information needed for recovery, the readout interface should be addressed before retraining the representation.

\section{Mechanistic Diagnosis of All-Slot Suppression}
\label{sec:failure}

Our analysis treats all-slot suppression as a localization problem. We examine the speaker-score structure at the output, the separability of suppressed speech and true silence before the speaker head, and the effect of temporal access and temporal order on readout. These analyses are designed to distinguish information loss in the learned representation from limitations of the framewise readout.

Mechanism analyses use AISHELL-4, AliMeeting, and AMI SDM. For the reader experiments in Secs.~2.2--2.3, 415 training recordings are split by recording into 373 for fitting and 42 for checkpoint selection. The selected readers are evaluated on a disjoint 35-recording development set. Each reader is trained with three random seeds, and results are averaged.

\subsection{Output Structure under All-Slot Suppression}

To understand what happens to the speaker scores during all-slot suppression, we examine the overall level of the four speaker-slot scores during suppression and the speaker information retained in their ordering. For each 80-ms frame $t$, let $z_{t,k}$ denote the logit of speaker slot $k\in\{1,\ldots,K\}$ and $p_{t,k}=\sigma(z_{t,k})$ its posterior, where $\sigma$ is the sigmoid function. After fixed postprocessing, $a_{t,k}\in\{0,1\}$ denotes the activity decision. A suppressed frame contains exactly one active reference speaker and satisfies $a_{t,k}=0$ for all four slots. Across the development recordings and three operating points, these frames account for 48.2\% of pooled baseline Miss time.

We summarize the overall score of the four slots by their mean, which we call the common logit level,
\begin{equation}
c_t=\frac{1}{K}\sum_{k=1}^{K}z_{t,k}.
\label{eq:common_logit}
\end{equation}
A lower $c_t$ in Eq.~\eqref{eq:common_logit} indicates a lower average score across the four slots. For single-speaker frames, we measure how clearly the correct speaker is separated from the other slots using the reference-speaker margin,
\begin{equation}
m_t=z_{t,\mathrm{ref}}-\max_{\substack{1\leq j\leq K\\j\ne\mathrm{ref}}}z_{t,j}.
\label{eq:reference_margin}
\end{equation}
Here $K=4$, and $\mathrm{ref}$ denotes the arrival-order slot assigned to the active reference speaker. A smaller $m_t$ in Eq.~\eqref{eq:reference_margin} means that the correct speaker has less advantage over its strongest competitor.

Across the AISHELL-4, AliMeeting, and AMI SDM development sets, suppressed frames have a lower common logit level and a smaller reference-speaker margin than correctly detected single-speaker frames. The model therefore assigns lower activity scores overall and separates the correct speaker less clearly from the competing slots.

Fig.~\ref{fig:retained_information}a shows a suppressed interval where the correct speaker retains the highest logit. Pooled across the three operating points, the correct speaker remains the highest-scoring slot on 76.9\% of suppressed frames, compared with 43.4\% from always selecting the most frequent reference slot. Because the logits still preserve useful speaker information, we ask whether the representation before the speaker head also preserves evidence that speech is present.

\subsection{Suppressed Speech Remains Distinguishable from Silence}

If the pre-head representation has already lost speech evidence, suppressed speech should be hard to distinguish from true silence. We test their separability with the diagnostic reader in Fig.~\ref{fig:retained_information}b. Let $S$, $F$, and $Z$ denote correctly detected single-speaker speech, suppressed speech, and true silence. The reader learns to separate speech from silence using $S$ and $Z$. The $F$ frames are withheld for evaluation.

\begin{figure*}[t]
\centering
\includegraphics[width=0.957\textwidth]{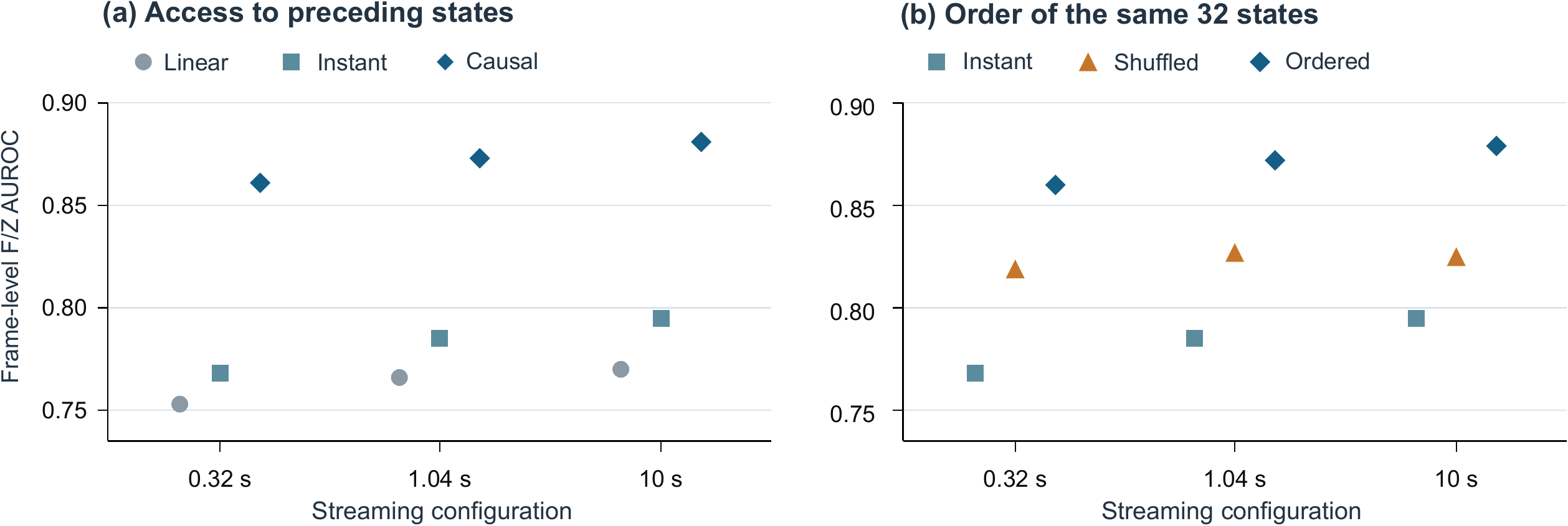}
\caption{Frame-level AUROC for distinguishing suppressed speech (F) from true silence (Z) on the AISHELL-4, AliMeeting, and AMI SDM development recordings, averaged over three seeds. (a) Linear, Instant, and Causal readers. (b) The fixed Causal reader receives the same 32 preceding states in their original order or randomly shuffled. Instant is shown for comparison.}
\label{fig:mechanism_readout}
\end{figure*}

The 42-recording validation split selects reader checkpoints from the same $S/Z$ task. No $F$ frame enters fitting, normalization, or checkpoint selection.

The reader applies layer normalization~\cite{ba2016layernorm}, a 64-dimensional ReLU projection, a 64-dimensional GRU~\cite{cho2014gru}, and a linear output layer to the 192-dimensional pre-head representation $h_t$. Resetting the GRU state at every frame restricts the reader to the current $h_t$. We evaluate its speech score by the frame-level F/Z area under the ROC curve (AUROC)~\cite{fawcett2006roc} on the 35-recording development set.

Frame-level F/Z AUROC ranges from 0.768 to 0.792 across the three streaming configurations. Each of AISHELL-4, AliMeeting, and AMI SDM shows the same separation. Suppressed speech therefore remains distinguishable from true silence in the pre-head representation.

\subsection{Temporal Readout Exposes Additional Surviving Evidence}

The remaining question is how much useful evidence lies beyond the current hidden state. A causal reader should gain from preceding states if such evidence is distributed across time. The readers are trained with $S$ and $F$ as speech and $Z$ as silence.

Linear applies a single affine projection to the current state,
$\ell_t=\mathbf{w}^{\top}h_t+b$, followed by
$q_t=\sigma(\ell_t)$, where $\mathbf{w}\in\mathbb{R}^{192}$ and $b\in\mathbb{R}$ are learned parameters and $q_t$ is the speech probability. Instant uses layer normalization, a
$192\!\rightarrow\!64$ ReLU projection, a 64-dimensional GRU, and a
linear output layer. Its recurrent state is reset at every frame, so its
output depends only on the current $h_t$. Causal uses the same nonlinear
architecture but carries the recurrent state across frames. All three
readers follow the recording-level training and model-selection split
described above and are evaluated on the 35-recording development set.

Across the 0.32-s, 1.04-s, and 10-s configurations, Linear obtains frame-level F/Z AUROC of 0.753, 0.766, and 0.770 (Fig.~\ref{fig:mechanism_readout}a). Instant reaches 0.768, 0.785, and 0.795. Causal reaches 0.861, 0.873, and 0.881, gaining 0.108, 0.108, and 0.111 over Linear. Causal performs better on each corpus. Nonlinear mapping of the current state provides a modest gain. Access to preceding states produces a larger improvement.

We freeze the trained Causal reader and test different history lengths, with the hidden states either in their original order or randomly shuffled. The most recent 16 ordered frames remain within 0.004--0.006 AUROC of full-history performance across the three configurations. Shuffling the same states lowers AUROC to 0.838, 0.849, and 0.848, which remains above the corresponding Instant results. With 32 frames, ordered history reaches 0.860/0.872/0.879, compared with 0.819/0.827/0.825 after shuffling (Fig.~\ref{fig:mechanism_readout}b). Even after shuffling, preceding states improve discrimination between suppressed speech and silence. Preserving their temporal order provides a further gain.

We call this pattern a temporal readout mismatch. The speaker head maps each hidden state independently, but useful speech evidence extends across neighboring states. Access to preceding states therefore exposes information unavailable from the current state alone, and preserving their order adds a further gain.

\section{Mechanism-Guided Recovery}
\label{sec:method}

Retraining the full model is costly and disproportionate when the information needed for recovery is already present in its frozen representations. Section~2.3 shows that reading recent hidden states gives access to speech evidence that the framewise speaker head does not fully use. We therefore test whether all-slot suppression can be repaired without updating Sortformer. We introduce Hidden-Evidence Top-Slot Recovery (HTR), which uses the hidden sequence to decide whether speech should be recovered and the original speaker ranking to select the slot.

Let $h_t\in\mathbb{R}^{192}$ denote the frozen pre-head representation. HTR trains a causal speech-presence reader,
\begin{equation}
q_t=\sigma\!\left(g_\phi(h_{\leq t})\right),
\label{eq:htr_reader}
\end{equation}
where $h_{\leq t}$ is the hidden sequence through frame $t$ and $\phi$ denotes the reader parameters. The reader $g_\phi$ consists of layer normalization, a $192\!\rightarrow\!64$ ReLU projection, a 64-dimensional unidirectional GRU, and a linear output layer. Training uses the current-frame any-speech target
\begin{equation}
y_t^{\mathrm{sp}}=\bone[N_t^{\mathrm{ref}}>0],
\label{eq:speech_label}
\end{equation}
where $N_t^{\mathrm{ref}}$ counts active reference speakers and $\bone[\cdot]$ is the indicator function. Binary cross-entropy trains the score in Eq.~\eqref{eq:htr_reader} against the target in Eq.~\eqref{eq:speech_label}. Training uses no speaker-identity labels. The Sortformer backbone, speaker head, and original posteriors $p_{t,k}$ remain frozen.

HTR restricts recovery to baseline frames with no active speaker, $\sum_{k=1}^{K}a_{t,k}=0$. When $q_t\geq\theta$, where $\theta$ is the recovery threshold, the original posterior ranking determines the recovered slot,
\begin{equation}
 k_t^*=\arg\max_k p_{t,k},\qquad p'_{t,k_t^*}=\max(p_{t,k_t^*},0.99),
\label{eq:recovery}
\end{equation}
and all other posterior values remain unchanged. If recovery is not triggered, $p'_{t,k}=p_{t,k}$ for every slot. The same fixed postprocessing specification decodes the posteriors modified by Eq.~\eqref{eq:recovery}.

The causal reader accesses no future neural states. A bounded buffer retains the original posteriors until the baseline activity decision is finalized. The complete recovery path adds six 80-ms frames, or 0.48~s, of fixed decision latency.

\section{Evaluation}
\label{sec:results}

\subsection{Experimental Protocol}
\label{sec:protocol}

We evaluate Streaming Sortformer v2.1~\cite{nvidia2026sortformerv21} at its 0.32-s, 1.04-s, and 10-s operating points. These labels denote the frozen Sortformer operating points. HTR adds a fixed decision latency of 0.48~s. The backbone, speaker head, original activity threshold, cache behavior, and postprocessing remain fixed. HTR training uses the full 415-recording pool introduced in Sec.~2. The disjoint 35-recording development set selects the HTR checkpoint and recovery threshold for each operating point. 

Final diarization results are reported on six evaluation
corpora~\cite{fu2021aishell4,yu2022m2met,carletta2006ami,vanseg2020dipco,watanabe2020chime6,yang2022ramc}. AISHELL-4, AliMeeting, AMI SDM, and DiPCo form the in-domain
evaluation set for Streaming Sortformer.  CHiME-6 and RAMC form the out-of-domain evaluation set.

AliMeeting, AMI, DiPCo, CHiME-6, and RAMC use all public evaluation recordings. Complete AISHELL-4 test meetings exceed the model's four-speaker capacity. We therefore use 31 deterministic, non-overlapping excerpts from 17 parent meetings, ending each excerpt before a fifth cumulative reference speaker appears. All corpora use their standard public benchmark annotations, converted to RTTM where necessary. AMI and AliMeeting follow the original benchmark references. The Streaming Sortformer model-card evaluation uses forced-alignment references for these corpora, so its absolute DER values are not directly comparable.

Two controls test simpler explanations for HTR's gains. If all-slot suppression mainly reflects an overly conservative activity threshold, changing the global operating point should recover missed speech without accessing the hidden representation. Global-Threshold therefore retunes one activity threshold shared by all speaker slots, selected on the 35-recording development set separately for each operating point. If temporal integration of the final speaker scores is sufficient, access to the pre-head representation should not be necessary. Temporal-Logits follows the HTR training and recovery procedure using the four final pre-sigmoid speaker logits as input, under the same added latency as HTR.

We report DER, Miss, false alarm (FA), and speaker confusion. Scoring uses zero collar, includes overlap, applies one speaker mapping per recording, and pools errors by reference-speaker time. Paired 95\% confidence intervals are estimated from 10,000 corpus-stratified recording/session bootstrap samples~\cite{efron1979bootstrap}, with AISHELL-4 excerpts from the same parent meeting grouped into one resampling unit.

\subsection{Results and Discussion}

HTR reduces Miss by 7.08 to 7.37 percentage points, with suppressed frames accounting for 91.2\% to 92.0\% of the reduction (Table~\ref{tab:mechanism_closure}). On these frames, 83.0\% to 86.3\% of the Miss reduction remains as net error reduction after accounting for changes in FA and speaker confusion, supporting recovery using the original speaker ranking. Across AISHELL-4, AliMeeting, and AMI SDM, pooled DER decreases by 4.08 to 4.64 points. Paired confidence intervals for the overall DER improvement exclude zero at all three operating points.

\begin{table}[!ht]
\centering
\caption{Results pooled by duration across AISHELL-4, AliMeeting, and AMI SDM. DER is in \%; $\Delta$ denotes HTR minus Baseline in percentage points. The last two rows give the share of total Miss reduction on $F$ and the ratio of net error reduction to Miss reduction within $F$.}
\label{tab:mechanism_closure}
\vspace{6pt}
\normalsize
\begin{tabular}{lccc}
\toprule
Measure & 0.32~s & 1.04~s & 10~s \\
\midrule
Baseline DER & 23.41 & 23.50 & 21.91 \\
Global-Threshold DER & 22.22 & 22.22 & 20.29 \\
Temporal-Logits DER & 21.71 & 21.25 & 19.89 \\
\textbf{HTR DER} & \textbf{19.33} & \textbf{18.86} & \textbf{17.28} \\
\midrule
HTR $\Delta$Miss & $-7.08$ & $-7.37$ & $-7.13$ \\
HTR $\Delta$FA & $+2.03$ & $+1.82$ & $+1.67$ \\
HTR $\Delta$Conf & $+0.97$ & $+0.92$ & $+0.83$ \\
\midrule
Miss reduction on $F$ (\%) & 91.2 & 91.6 & 92.0 \\
Net error / Miss reduction (\%) & 83.0 & 84.8 & 86.3 \\
\bottomrule
\end{tabular}

\end{table}

Global threshold retuning does not account for the recovery achieved by HTR. Even after selecting a new operating point on the development set, Global-Threshold remains 2.89--3.36 DER points behind HTR, with paired confidence intervals excluding zero at 0.32 s, 1.04 s, and 10 s. All-slot suppression therefore cannot be reduced to a simple operating-point error. Temporal-Logits also improves over the baseline but remains 2.39--2.61 points behind HTR, with paired confidence intervals again excluding zero. Temporal modeling of the final speaker scores alone therefore cannot match the recovery obtained from the pre-head sequence.

As shown in Table~\ref{tab:six_corpus}, HTR reduces DER by 2.18 to 2.62 points on DiPCo, which
belongs to Sortformer's training domain but was not used
to train HTR. CHiME-6 and
RAMC were also absent from HTR training and lie outside
Sortformer's training domain. DER falls by 2.14 to 3.02
points on CHiME-6 and 2.42 to 2.89 points on RAMC.
These gains show that HTR generalizes to new corpora,
including conditions outside Sortformer's training
domain, without retraining or threshold adjustment.

\begin{table}[!ht]
\centering
\caption{DER (\%) on six corpora, reported as Baseline / HTR. Domain groups refer to Sortformer. HTR uses fixed checkpoints and thresholds across corpora.}
\label{tab:six_corpus}
\vspace{6pt}
\normalsize
\begin{tabular}{lccc}
\toprule
Corpus & 0.32~s & 1.04~s & 10~s \\
\midrule
\multicolumn{4}{l}{\textit{In-domain}} \\
AISHELL-4 & 15.68 / \textbf{10.99} & 14.40 / \textbf{9.84} & 12.96 / \textbf{8.43} \\
AliMeeting & 21.01 / \textbf{18.05} & 20.94 / \textbf{16.77} & 19.51 / \textbf{15.48} \\
AMI SDM & 32.71 / \textbf{27.45} & 34.05 / \textbf{28.67} & 32.13 / \textbf{26.54} \\
DiPCo & 36.01 / \textbf{33.83} & 34.19 / \textbf{31.88} & 34.00 / \textbf{31.38} \\
\midrule
\multicolumn{4}{l}{\textit{Out-of-domain}} \\
CHiME-6 & 53.31 / \textbf{50.29} & 54.06 / \textbf{51.92} & 55.16 / \textbf{52.98} \\
RAMC & 24.23 / \textbf{21.81} & 24.16 / \textbf{21.27} & 23.27 / \textbf{20.40} \\
\bottomrule
\end{tabular}

\end{table}

\section{Conclusion}

We identify temporal readout mismatch as a source of all-slot suppression in Streaming Sortformer. During suppression, the correct speaker often remains top-ranked at the output, and the pre-head representation retains speech evidence that becomes more accessible with ordered temporal context. HTR exploits these two surviving signals with Sortformer frozen and outperforms both global threshold retuning and temporal modeling of the final speaker scores. These results show that missed speech can arise from readout failure despite retained internal evidence, making temporal readout design an important consideration for similar streaming architectures.

\normalsize
\clearpage
\noindent\textit{Funding:} This work was supported by the Internal Research Project of Xi'an Jiaotong-Liverpool University (RDF-24-01-016).
\par\noindent\textit{Compliance with Ethical Standards:} This study uses only publicly available speech corpora for secondary analysis and involves no new participant recruitment or data collection. No additional ethical approval was required for this secondary analysis. The authors declare no relevant financial or non-financial conflicts of interest.
\balance
\bibliographystyle{IEEEbib}
\bibliography{refs}

\end{document}